# Virtual probes and recovery of electron energy distribution from current-voltage characteristics

Vladimir I. Kolobov[a*] and Robert R. Arslanbekov[b]

[a] The University of Alabama in Huntsville, Huntsville, AL 35899, USA

[b] CFD Research Corporation, Huntsville, AL 35806, USA

[*] Corresponding author: vik0001@uah.edu

A Langmuir probe poses an inverse problem in kinetic theory, since the measured current-voltage characteristic (CVC) is an integral of the electron energy probability function (EEPF) with a kernel representing the probability that an electron of a given energy reaches the probe. Classical theory gives this kernel in two limits, free flight and diffusion, where the EEPF is recovered from the second or the first derivative of the CVC. We compute the kernel with virtual probes (kinetic simulations of the plasma perturbed by spherical, cylindrical, and planar probes) and recover the EEPF by fitting the virtual probe to the CVC itself, instead of taking its second derivative, as in most measurements. For a sphere, neither derivative formula is adequate at mean free paths between about 0.01 and 1 probe radii (the second derivative overestimates the electron temperature by 3 percent at a mean free path of one radius and by 31 percent at 0.1 radius), and for a wire this range moves to longer mean free paths. In twin experiments with 1 percent noise, the inversion recovers the logarithm of the EEPF with a mean error of 0.003–0.07 over three orders of magnitude of the mean free path. However, the CVC does not identify its own kernel, which depends on the particle transport controlled by gas pressure, collision cross sections, and geometry. For published argon data, an accurate wire-probe kernel gives densities in a capacitive discharge at 1–3 Torr that are 26–80 percent higher than those obtained with the collisionless kernel used in the experiments.

## I. INTRODUCTION

The Langmuir probe is the oldest and still the most informative diagnostic of low-temperature plasma [1–3]. The current collected by a small electrode biased relative to the plasma, recorded as a function of bias, is the current-voltage characteristic (CVC), with ion, retarding, and electron-saturation parts separated by the floating potential $V_f$ and the plasma potential $V_s$. For electrons that reach the probe without collisions, the current of the retarding branch is an integral of the distribution over energies above the barrier, and its second derivative with respect to the bias gives the electron energy probability function (EEPF), which is the Druyvesteyn formula [4]. This formula holds for a convex probe of any shape and is therefore widely used [2,5].

The steady-state CVC depends on a few dimensionless parameters: the ratio of the probe size $a$ to the Debye length $\lambda_D$, the ratios of the ion and electron temperatures and masses, and the ratios of the mean free paths to the probe size. Without collisions, the CVC can be computed with equal masses and assembled for a given gas [6–8]. However, ions are accelerated in a long presheath, and rare collisions change their current [9–11]. For electrons, the probe becomes a sink that depletes the distribution around it when the mean free path $\lambda$ is comparable with the probe [12–15]; for ions, charge exchange destroys the orbital motion and feeds the orbits that the collisionless theory leaves empty [16,17].

Different electron groups control different parts of the CVC, and the slope of the electron current of a non-Maxwellian plasma describes none of them [2,18]. The attracted species is filtered in velocity space: orbits bound in a well of the effective potential are empty in the stationary collisionless theory, are filled according to the history of the bias in time-dependent simulations [19,20], and are fed by charge exchange, so that the measured ion current lies between the predictions of the orbital and radial theories [11,21].

Recovering the EEPF from the CVC meets three difficulties [2]: (i) the second derivative amplifies every error in the measured current, (ii) the tail needs three to four orders of magnitude of the current, beyond which the second derivative of the ion current takes over, and (iii) the Druyvesteyn formula requires that electrons cross the perturbed region without collisions. In the opposite limit, $\lambda \ll a$, the EEPF is carried by the first derivative of the CVC [3,14], and collisional probe theory joins the two limits with a sink parameter. For a known sink parameter, the EEPF was recovered by successive approximations [22,23] and by regularizing algorithms, which placed the second-derivative formula at sink parameters below about 1 and the first-derivative formula above about 10 [24]. Published sink parameters of a cylindrical probe differ by up to an order of magnitude [23], because each truncates the logarithm of the infinite cylinder at a different length, and at a few Torr even the thinnest probes leave the collisionless regime [2,15].

In the present paper, we describe an approach that addresses these difficulties with one tool, which we call a virtual probe (VP), a kinetic simulation of the region perturbed by the probe that returns the CVC for a given EEPF, probe, gas, and bias, as the instrument would measure it. The virtual probes are built from the hierarchy of models of the Plasma Adaptive Mesh and Algorithm Refinement (PAMAR) framework [8,25]. We then recover the EEPF by fitting the virtual probe to the measured CVC and formulate this inverse problem as optimizing a discrete loss (ODIL) [26] with exact derivatives of the forward model. The inversion requires no data derivatives, can fit the total current with an accurate ion model, and replaces the requirement of a collisionless probe with that of a correct kernel.

# II. VIRTUAL PROBES

## A. Statement of the problem and the hierarchy of models

We consider a perfectly absorbing probe in an unmagnetized plasma with the density $n_\infty$ and temperatures $T_e$ and $T_i$ (in energy units) far from the probe. The probe potential $V$ is counted from the plasma potential, and $\chi_p = -eV/T_e$ is the dimensionless drop, positive on the retarding branch for electrons. The probe is a sphere of radius $a$, a cylinder of radius $a$ (infinite, or of length $L$), or a disk of radius $a$ that collects on one face. A probe of finite length is modeled by a prolate ellipsoid with the semi-axes $a$ and $c = L/2$, or by a wire with flat ends on a mesh with cut cells. The collisionless currents $i_s$ are given in units of the random current of the species $s$ with the temperature $T_s$ and the mass $m_s$, $Sn_\infty(T_s/2\pi m_s)^{1/2}$, where $S$ is the collecting area. Because the mass enters the steady collisionless problem only through the flux, the measured current is assembled from these functions as

$$I(V) = eSn_\infty[(T_e/2\pi m)^{1/2} i_e(-eV/T_e) - (T_i/2\pi M)^{1/2} i_i(eV/T_i)], \tag{1}$$

where $m$ and $M$ are the electron and ion masses, and each function is taken at the drop that the species sees. The floating potential is the root of the bracket (values in the Supplemental Material, SM, Sec. S1). With collisions, the unit of each branch contains its own transport coefficient, and the ratio of the two units is the ratio of the mobilities, not $(m/M)^{1/2}$.

Electrons scatter elastically on atoms. The energy exchanged in a collision, of the order of $m/M$, is neglected on the scale of the probe unless stated otherwise, so that scattering relaxes the distribution toward its angular mean (the Lorentz model),

$$C_e f = \nu_m(f_0 - f), \;\; f = f_0(\mathcal{E}) + f_1(\mathcal{E})\mu, \tag{2}$$

where $C_e$ is the collision term, $\mathcal{E} = \varepsilon + U(r)$ is the total energy of an electron with the kinetic energy $\varepsilon$ and the potential energy $U(r)$, $\nu_m$ is the momentum-transfer frequency, $f_0$ is the isotropic part of the distribution at a given point of the perturbed region, $f_1$ is its directed part, and $\mu$ is the cosine of the pitch angle. We quote the collisionality through the mean free path $\lambda = v_T/\nu_m$ of an electron of speed $v_T = (2T_e/m)^{1/2}$. With elastic scattering alone, the total energy of an electron is conserved between the plasma and the probe. Therefore, each electron energy group is an independent linear problem, which is the approach of nonlocal electron kinetics [27,28] applied to the region perturbed by the probe. Ions undergo charge exchange with a constant mean free path $\lambda_i$.

Table I lists the models, which include, for each geometry, at least one reference that is exact for one collision model (isotropic scattering with the momentum-transfer frequency, Eq. (2)) and reduced models that are fast enough for the inverse problem. The reduced models are the Fokker-Planck equation for $f_0$ at fixed total energy in two space dimensions and the drift-diffusion equations, both on body-fitted spheroidal meshes (and on a quadtree with cut cells for a wire), and a solver with kinetic (particle) ions on the same meshes, which we call VP2D.

**TABLE I. Models of the virtual probes. MoC: method of characteristics; FP: Fokker-Planck model at fixed total energy; MC: Monte Carlo.**

| Model | Geometry | Collisions | Role | Verification |
| --- | --- | --- | --- | --- |
| MoC in $\mathcal{E}$, $\ell$, with Poisson | sphere, infinite cylinder | none | collisionless CVC, both species, self-consistent field | Laframboise tables: 0.00–0.02 % (sphere, $a/\lambda_D \leq 20$), median 0.02 % (cylinder, 56 entries) |
| orbit integration | sphere | elastic, any $\lambda$ | exact kernel of repelled electrons | MoC without collisions; grid extrapolation |
| MC, test electrons | sphere, cylinder, ellipsoid, wire, disk | elastic | reference kernel in a given field | collisionless current of a convex probe; orbit integration for the sphere within 2 % |
| backward orbit tracing | disk without a guard ring | none | current of any anisotropic distribution | isotropic current $e^{-\chi_p}$ for any sheath |
| FP for $f_0(\boldsymbol{r}, \mathcal{E})$ | sphere (1D), ellipsoid and disk (2D) | elastic; quasi-elastic energy loss | kernel in the transition and diffusion regimes; self-consistent field | MC within 4–6 % with the wall closure of Eq. (6) |
| drift-diffusion with Poisson | ellipsoid, wire (cut cells), disk | fluid | field; ions at short $\lambda_i$ | Laplace limit to $3 \times 10^{-4}$; cut cells |
| | | | | against body-fitted mesh within 1–2 % |
| VP2D: particle ions with Poisson | disk, sphere (2D mesh) | charge exchange | ion branch in the self-consistent field | MoC for the sphere within 0.2 % |

## B. Collisionless probes

Around a sphere or an infinite cylinder, the motion has two invariants, the energy and the angular momentum, which combine into the effective potential

$$U_\ell(r) = q_s\phi(r) + m_s\ell^2/2r^2, \;\; B_{out}(r,\ell) = max_{s \geq r} U_\ell(s), \;\; B_{in}(r,\ell) = max_{a \leq s \leq r} U_\ell(s). \tag{3}$$

Here $q_s$ and $m_s$ are the charge and mass of the species, $\phi$ is the potential, $\ell$ is the angular momentum per unit mass, and $B_{out}$ and $B_{in}$ are the barriers of the effective potential outside and inside the radius $r$. In a stationary collisionless plasma, the distribution is constant along every orbit. We denote by $f_\infty(\varepsilon)$ the isotropic distribution of the undisturbed plasma far from the probe. Points of phase space whose orbits originate in the plasma without striking the probe carry this value, and the loss cone and bound orbits are empty. The densities and fluxes are integrals of $f_\infty$ over the populated region, the potential follows from the Poisson equation, and the outer boundary condition is matched to the far field ($r^{-2}$ for the sphere and $r^{-1}$ for the cylinder). The ion currents of the sphere and the cylinder agree with the tables of Laframboise [7]. The solution takes seconds per bias, and exact Jacobians with respect to the potential and to the EEPF are available for the sphere, which the inverse problem of Section III uses.

For a repelled species in a monotone field, every particle that reaches a convex surface came from the plasma, so the current of an isotropic distribution is the same for every shape of the probe and of its sheath: $i_e = e^{-\chi_p}$ for a Maxwellian, and the Druyvesteyn integral for any $f_0$ [5]. Our solvers confirm this to four or five digits in the self-consistent fields (SM, Sec. S1). The geometry enters the collisionless CVC only through the attracted current. Figure 1 shows the CVC of a sphere, an infinite cylinder, a disk, and a plane with a guard ring at $a = \lambda_D$ and $T_i = T_e$, computed with equal masses and assembled for argon using Eq. (1). The retarding branches coincide. Above the plasma potential, with the attracting drop $\chi$ in units of $T_e$, the current of the sphere grows as $1 + \chi$, that of the cylinder as the square root of $\chi$, and that of the guard-ring plane stays flat [1,29]. A wire of finite length collects at its ends as a three-dimensional body (Section IV.D), consistent with particle simulations [30].

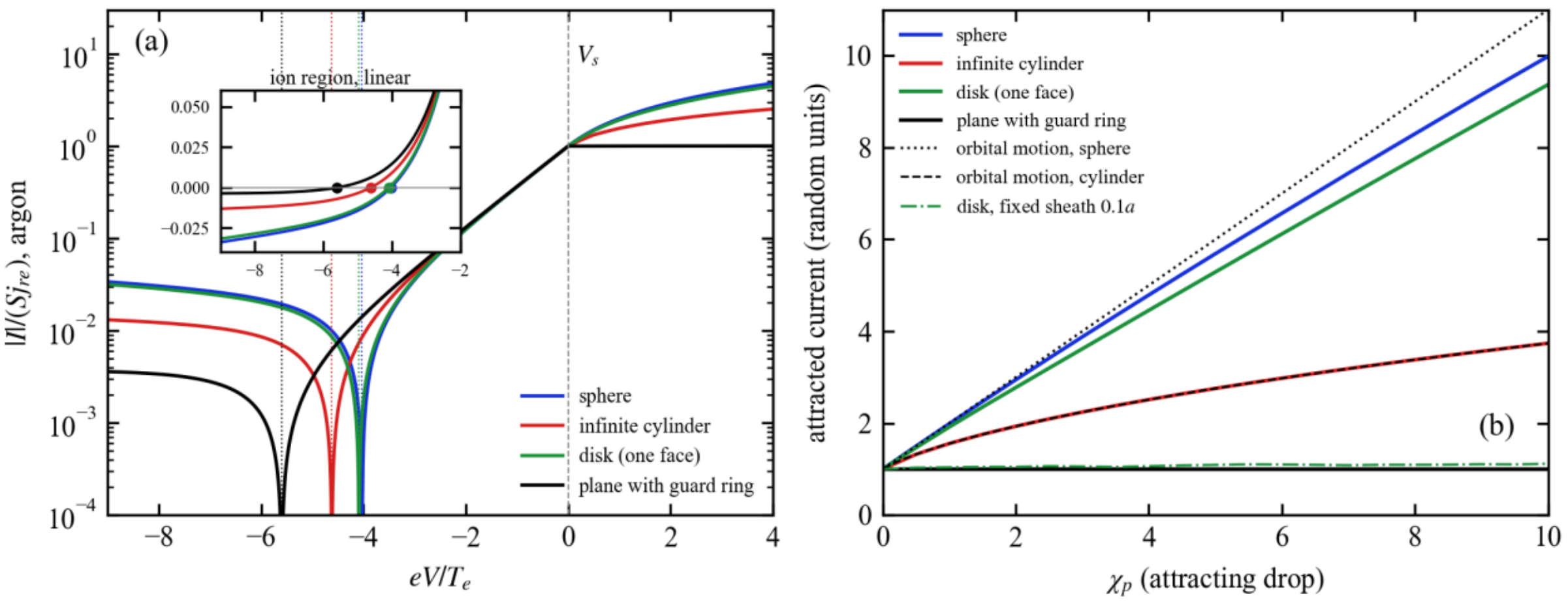

**FIG. 1. Collisionless CVC of a sphere, an infinite cylinder, a disk (one face), and a plane with a guard ring at $a = \lambda_D$ and $T_i = T_e$, assembled for argon. (a) Magnitude of the current per unit area in units of the electron random current density; dotted lines: floating potentials; inset: ion region on a linear scale. (b) Attracted current against the drop: dotted and dashed: orbital-motion limits; dash-dotted: disk with a fixed sheath of thickness $0.1a$ and no presheath, which collects the planar value.**

## C. Electrons with collisions: the kernel of the probe

Because elastic scattering conserves the energy, the electron current $i$ (the function $i_e$ of Eq. (1)) at the drop $\chi_p$ is a superposition of independent energy groups,

$$i(\chi_p) = \int_0^\infty G(\eta; \chi_p) F(\eta) d\eta, \;\; G = (\eta - \chi_p) K(\eta; \chi_p) H(\eta - \chi_p), \tag{4}$$

where $\eta = \mathcal{E}/T_e$ is the total energy in units of $T_e$, $F(\eta)$ is the EEPF of the undisturbed plasma in dimensionless form (defined below), which for a Maxwellian is $e^{-\eta}$, $H$ is the Heaviside function, and the current is normalized so that the collisionless kernel is $K = 1$. The kernel $K$, the collected current of an energy group over its collisionless value, contains the geometry, the field, and the collisions, and it is what the virtual probe computes. The function $G$ is the full kernel, which includes the collisionless weight.

The isotropic part of the electron distribution is $f_0(\boldsymbol{r}, \mathcal{E})$. Far from the probe, $f_0$ tends to the distribution of the undisturbed plasma, $f_\infty(\varepsilon)$, which is what the probe is meant to measure. Both are dimensional and normalized to the density, $\int_0^\infty \varepsilon^{1/2} f_\infty d\varepsilon = n_\infty$. $F$ is the same function in dimensionless form, $F(\eta) = f_\infty(\eta T_e)/[(2/\sqrt{\pi}) n_\infty T_e^{-3/2}]$, so that $F = e^{-\eta}$ for a Maxwellian and $(2/\sqrt{\pi}) \int_0^\infty \eta^{1/2} F \, d\eta = 1$; for a non-Maxwellian plasma, $T_e$ is a reference temperature that sets the energy unit. In the terminology of the probe literature [2], $F(\eta)$ and $f_0(\varepsilon)$ are electron energy probability functions (EEPF), and the electron energy distribution function (EEDF) proper, whose integral over the energy is the density, is $g(\varepsilon) = \varepsilon^{1/2} f_0(\varepsilon)$.

For the sphere, $K$ follows from the integration along the orbits with the source $\nu_m f_0$ and attenuation along each orbit [8], with a remaining uncertainty of 0.1 percent at $\lambda = 0.1a$ and 3 percent at $0.01a$ after extrapolation from three radial grids. For the other shapes, we solve the Fokker-Planck equation for the isotropic part at fixed total energy,

$$\nabla \cdot (v\mathcal{D}\nabla f_0) = 0, \quad \mathcal{D} = v^2/3\nu_m, \quad v = \left[2(\mathcal{E} - U(\boldsymbol{r}))/m\right]^{1/2}, \tag{5}$$

in the region accessible to the electron, with $f_0 = f_\infty(\mathcal{E})$ far away and the condition on the absorbing surface

$$\mathcal{D}\, \partial f_0/\partial n = c_w v f_0, \quad c_w = 1/2\beta, \quad \beta = 1 + Kn/(Kn + Kn_0), \quad Kn = \lambda_w/a, \tag{6}$$

where $n$ is the coordinate along the normal directed into the plasma, $Kn_0$ is the closure constant, and $\lambda_w$ is the mean free path at the wall. The half-range (Marshak) condition, $\beta = 1$, is accurate in the diffusion limit, where its extrapolation length, two-thirds of the mean free path, differs by 6 percent from the exact Milne value $0.7104\lambda$ of a plane, but gives twice the free-flight current, because an isotropic distribution with a small gradient cannot represent the empty loss cone. Flux matching, $\beta = 2$, gives the right free-flight limit and errs in between. Equation (6) interpolates between them with one constant. With $Kn_0 = 0.4$, the model stays within 4 percent of the references for the sphere, the cylinder, and ellipsoids with $c/a = 3$–30, and within 6 percent for the disk, when the outer surface is at $10a$. For a wire in an open plasma, a Monte Carlo reference based on reciprocity gives the closure constant 1.37 (SM, Sec. S2). For a sphere, Eq. (7) below agrees within 0.4 percent with the fit to the Monte Carlo results of Ref. [31] quoted in Ref. [32]. The dependence of the closure constant on the far field is the main uncertainty of the reduced model.

When the field depends on one coordinate and the sheath is thin, the solution of Eqs. (5) and (6) is

$$K(\eta; \chi_p) = 1/[\beta/2 + \Psi(\eta)(1 - \chi_p/\eta)], \quad \Psi = 3S_t/(16\pi C\lambda(\eta)), \tag{7}$$

where $S_t$ is the total area of the probe and $C$ is its capacitance (in units of length). Equation (7) with $\beta = 2$ is the kernel of collisional probe theory [12–14,24], and $\Psi$ is its sink parameter written through the area and the capacitance [32,33]: $3a/4\lambda$ for a sphere, $3\pi a/16\lambda$ for a thin disk (the same for one face and for the disk as a whole), and $(3\pi a/16\lambda)ln(L/a)$ for a long ellipsoid. The logarithm is that of the capacitance and needs no cutoff. For a wire with flat ends, the capacitance computed on a quadtree mesh with cut cells gives $L/2C = ln(L/a) - 0.38$ within 0.4 percent for $L/2a \geq 10$, in agreement with the asymptotic expansion for a cylinder of finite length [34], and the sink parameter of the wire then agrees within about 2 percent with the form that uses $ln(\pi L/4a)$ [2,3]. Sink parameters with a cutoff that contains the mean free path [32] underestimate the sink of a wire by up to an order of magnitude at long mean free paths, and their deficit falls as $\lambda^{-2}$ instead of $\lambda^{-1}$; the cutoffs of Refs. [12,22] are compared in the SM, Sec. S2.

**TABLE II. Collected electron current over the collisionless current, $K = i_e e^{\chi_p}$ (the kernel of Eq. (4) averaged over a Maxwellian), at $\chi_p = 2$ in the Laplace field with the outer surface at $10a$ and a constant collision frequency: sphere, integration along the orbits; disk, ellipsoids, and infinite cylinder, Monte Carlo.**

| $\lambda/a$ | **sphere** | **disk (one face)** | **ellipsoid** $c/a = 3$ | $c/a = 10$ | $c/a = 30$ | **infinite cylinder** |
| --- | --- | --- | --- | --- | --- | --- |
| 0.1 | 0.302 | 0.329 | 0.229 | 0.179 | 0.168 | 0.137 |
| 0.3 | 0.608 | 0.613 | 0.506 | 0.423 | 0.400 | 0.344 |
| 1 | 0.865 | 0.851 | 0.807 | 0.734 | 0.720 | 0.672 |
| 3 | 0.956 | 0.946 | 0.934 | 0.904 | 0.897 | 0.877 |

Table II and Fig. 2 show the results. It is seen that, per unit area, the disk and the sphere are depleted similarly, while a long probe is depleted much more (at the same radius and mean free path, the collected currents differ by a factor of two). A wire detects collisions at mean free paths several times longer than a sphere of the same radius. At $\lambda = 3a$, where the sphere is nearly collisionless, the cylinder still loses 12 percent of the current. The reason is the loss cone, whose solid angle falls as $(a/r)^2$ around a sphere and as $a/r$ around a cylinder. Scattering refills the cone at the cost of the current, so a small anisotropy at the edge of the collisionless region is not sufficient for the Druyvesteyn formula [5]. The reduction also depends on energy, since at a constant collision frequency the electrons that overcome a higher barrier are faster and have longer free paths, and $K$ therefore rises along the retarding branch. For an ellipsoid with $c/a = 10$, $a = \lambda_D$, and $T_i/T_e = 0.1$ in the self-consistent field, the electron current at $\lambda = 0.3a$ is 0.18 of the collisionless one at the plasma potential and 0.69 at $\chi_p = 10$. The characteristic is then not an exponential, and its logarithmic slope overestimates the temperature by 25 percent at $\chi_p = 2$. Figure 2(b) shows the same effect for a sphere, a disk, and an ellipsoid with $c = 100a$ in the field of the fluid model. A Druyvesteyn analysis of such a characteristic gives a different EEPF for each probe in the same plasma.

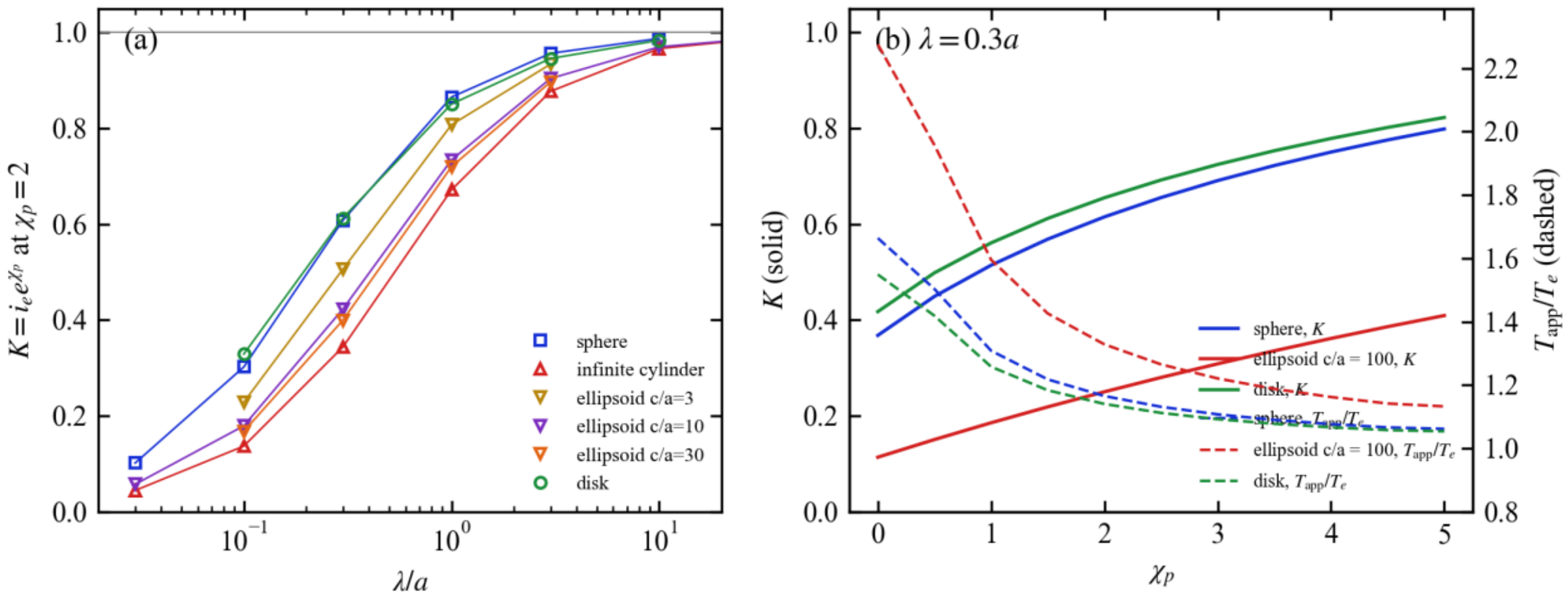

**FIG. 2. Dependence of the collisional CVC on the mean free path and the shape of the probe. (a) $K = i_e e^{\chi_p}$ at $\chi_p = 2$ against the mean free path for six shapes (Table II). (b) Retarding branch with Fokker-Planck electrons at $\lambda = 0.3a$ in the self-consistent fluid field, $a = \lambda_D$: $K$ (solid, left axis) and the apparent temperature (dashed, right axis) for a sphere, a disk, and an ellipsoid with $c/a = 100$.**

The sheath thickness also enters the kernel. Equation (7) assumes that an electron collides where its kinetic energy equals its total energy. For the sphere with the potential confined to a sheath of $0.1a$, the exact kernel has the form of Eq. (7) to 4–7 percent, but the fitted geometric factor $\gamma = \Psi\lambda/a$ rises from 0.31 at $\lambda = 10a$ to 0.71 at $0.01a$, toward the diffusion value 3/4. In a Coulomb field that fills the perturbed region, the kernel does not take this form (the misfit is about 30 percent), because the electrons collide where the potential has already reduced their kinetic energy. In the diffusion limit, the resistance of an energy group is proportional to $\int dr/\{r^2[\mathcal{E} - U(r)]^{3/2}\}$ for a constant collision frequency (the exponent is 1 for a constant mean free path), which is dominated by the region next to the probe and grows without bound as $\eta \rightarrow \chi_p$. For a thin wire with $a = 0.2\lambda_D$, the thin-sheath form overestimates the retarding current at $\chi_p = 5$ by 6 percent at $\lambda = 10a$ and by 60 percent at $0.3a$.

The fluid (drift-diffusion) model of electrons cannot be used on the retarding branch when the energy is conserved in the perturbed region, because an isothermal fluid keeps the electron temperature fixed while the electrons climb the retarding potential, and the retarding branch no longer has the slope of the electron temperature. In units of the field-free diffusion current, the repelled current of a sphere at $\chi_p = 5$ is 0.044 with space charge, compared with $e^{-5} = 0.0067$. The fluid description of electrons applies only when the energy relaxation length is short compared with the perturbed region (Section III.D). In the diffusion limit without space charge, the current of each species is proportional to the capacitance of the probe, so that the CVC of a thick sheath is the same for a sphere, a disk, and an ellipsoid in units based on the capacitance, while an infinite cylinder has no stationary solution and the length of the probe closes the problem (SM, Sec. S2).

## D. Which parts of the CVC carry which electron energies

Equation (4) shows how the information on the EEPF is distributed along the CVC. The current at the drop $\chi_p$ collects every electron with $\eta > \chi_p$, with a weight that grows linearly above the threshold. The slow electrons are therefore carried only by the part of the characteristic near the plasma potential, and the tail above an excitation threshold $\varepsilon^*$ only by the part at $\chi_p \geq \varepsilon^*/T_e$. In argon at $T_e$ of a few eV, this part lies near or beyond the floating potential, where the electron current is a small fraction of the ion current, so that the tail is only as accurate as the ion-current model. With 1 percent noise, the electron current falls below the noise at $\chi_p \approx 8$–9. The resolution matrix of the inverse problem, linearized about the solution, has a trace of 4–8, which means that about that many independent numbers are determined with 1 percent noise.

Collisions shift the weights, since in the kernel of Eq. (7) the electrons within $\eta - \chi_p \lesssim \eta/\Psi$ above the threshold are still collected as in free flight and the rest by diffusion. The second derivative then underestimates the body of the distribution more than its tail, and the tail appears hotter than it is. Above the plasma potential, the current carries the density but depends on the shape of the probe, on the sheath, and, with collisions, on a sheath many radii thick: in particle simulations of a small sphere, the attracted electron current fell by a factor of two at a pressure where the retarding branch was still nearly collisionless [35].

## E. The ion branch

The ion branch depends on the geometry even without collisions. At $\chi_p = 5$, $T_i = T_e$, and $a = \lambda_D$, a sphere collects 5.69 ion random currents per unit area, an infinite cylinder 2.76, one face of a disk 5.29, and a plane with a guard ring 1 [Fig. 1(b)], almost a factor of six apart. With cold ions, the orbital solutions pass into the radial-motion solutions [9,10], and for a thin cylinder a single charge exchange inside the sheath produces an ion of small angular momentum, so that the current departs from the orbital value at pressures where the mean free path is still hundreds of sheath radii [16]. With the orbit solver with charge exchange [8] in the loop, the inversion of Section III recovers a Maxwellian EEPF to 0.007–0.011 in $\ln F$ at ion mean free paths of 10, 3, and 1 probe radii. A disk without a guard ring still collects 88–96 percent of the current of a sphere at $a = 10\lambda_D$, and a radial model of cold ions with charge exchange gives only the decrease of the current with collisions [36]. Details are given in the SM, Sec. S1 (Fig. S1).

# III. RECOVERING THE EEPF FROM THE CVC

## A. Exact solutions: the second and the first derivatives

Without collisions, $K = 1$, and two differentiations of Eq. (4) give the Druyvesteyn formula [4],

$$d^2i/d\chi_p^2 = F(\chi_p). \tag{8}$$

In the opposite limit, $\Psi \gg 1$, the current of Eq. (7) becomes $i \approx \int_{\chi_p}^{\infty} \eta F/\Psi \, d\eta$, so that

$$-di/d\chi_p = \chi_p F(\chi_p)/\Psi(\chi_p), \tag{9}$$

and the distribution is carried by the first derivative [3,14]. With $\Psi \propto \eta^{-1/2}$ for a constant collision frequency, Eq. (9) reads $F \propto -i' \chi_p^{-3/2}$, and for a constant mean free path, $F \propto -i'/\chi_p$. Between the two limits, Eq. (4) is a Volterra equation of the first kind for $F$, and for a kernel that equals unity at the threshold, two differentiations turn it into an equation of the second kind,

$$F(\chi_p) = i''(\chi_p) - \int_{\chi_p}^{\infty} (\partial^2 G/\partial \chi_p^2) F(\eta) d\eta, \tag{10}$$

which shows what the Druyvesteyn formula omits: the integral term, which vanishes without collisions and grows with $\Psi$.

A third exact solution, for an anisotropic distribution measured with a one-sided planar probe [37,38], gives the isotropic and directed parts of the distribution from the currents at several orientations (SM, Sec. S3).

## B. Where the derivatives fail

We use the exact kernel of the sphere to determine the range of validity of each formula, taking as the test distribution a Maxwellian with a 10 percent tail at three times the temperature,

$$F = 0.9e^{-\eta} + 0.1 \cdot 3^{-3/2} e^{-\eta/3}, \tag{11}$$

whose knee near $\eta = 5.8$ is the feature that a diagnostic must resolve; below, it is called the two-temperature (two-T) distribution. Table III and Fig. 3 give the results for noise-free data in the thin sheath. It is seen that the Druyvesteyn formula returns the temperature of a Maxwellian to within 0.8 percent at $\lambda = 3a$ and 2.9 percent at $\lambda = a$, but gives a temperature 11 percent too high at $0.3a$ and 31 percent too high at $0.1a$. The distortion is concentrated at low retarding potential, as explained in Section II.D. The first-derivative formula approaches the true distribution only slowly: the recovered two-T distribution at $\chi_p = 6$ rises from 0.05 of the true one at $\lambda = a$ to 0.83 at $0.01a$. With Fokker-Planck kernels, its error in $\ln F$ levels off at 0.11 for the thin sheath of Table III (thickness $d = 0.1a$) and at 0.35 in the Coulomb potential even at $\lambda = 0.001a$, because the diffusion resistance contains the region of the sheath, where the kinetic energy depends on $\eta - \chi_p$ and not on $\eta$ alone. For thinner sheaths, the error has a part that falls with the mean free path and a floor that follows the sheath thickness (0.021 for $d = 0.01a$ and 0.004 for $d = 0.001a$; SM, Sec. S6). The first-derivative formula therefore requires both $\lambda \ll a$ and $d \ll a$; the Fokker-Planck kernel cannot test the classical condition $d \ll \lambda$ [3,14], which concerns a collisionless sheath. For the sphere, neither derivative is adequate for $0.01 \lesssim \lambda/a \lesssim 1$, and for a long probe this range moves to longer mean free paths by the logarithm of its length. For the lumped kernel of Eq. (7), the limits are $\Psi \lesssim 1$ for the second derivative and $\Psi \gtrsim 10$ for the first [24], that is, $0.075 \lesssim \lambda/a \lesssim 0.75$ for a sphere; the exact kernel extends this range toward shorter mean free paths.

**TABLE III. Recovering the distribution of a spherical probe from noise-free data in the thin sheath (thickness $0.1a$) with the exact kernel. $T_{app}$: apparent temperature of a Maxwellian (units of $T_e$) fitted over $\chi_p = 2$–$6$ from $i''$ and from $-i'\chi_p^{-3/2}$; $F_D/F$ and $F_1/F$: the two-T distribution of Eq. (11) recovered by the two formulas, divided by the true one, at $\chi_p = 2$ and 6; $\gamma$: fitted geometric factor $\Psi\lambda/a$.**

| $\lambda/a$ | $ie^{\chi_p}$ at $\chi_p = 2$ | $T_{app}$ from $i''$ | $F_D/F$ at 2 / 6 | $\gamma$ | $T_{app}$ from $-i'$ | $F_1/F$ at 2 / 6 |
|---|---|---|---|---|---|---|
| 10 | 0.993 | 1.002 | 0.99 / 0.99 | 0.31 | 0.717 | 0.01 / 0.00 |
| 3 | 0.975 | 1.008 | 0.95 / 0.98 | 0.33 | 0.719 | 0.04 / 0.02 |
| 1 | 0.919 | 1.029 | 0.84 / 0.93 | 0.38 | 0.726 | 0.14 / 0.05 |
| 0.3 | 0.730 | 1.115 | 0.51 / 0.76 | 0.48 | 0.752 | 0.41 / 0.18 |
| 0.1 | 0.432 | 1.311 | 0.19 / 0.46 | 0.59 | 0.805 | 0.75 / 0.43 |
| 0.03 | 0.172 | 1.601 | 0.05 / 0.19 | 0.67 | 0.872 | 0.96 / 0.70 |
| 0.01 | 0.063 | 1.789 | 0.01 / 0.07 | 0.71 | 0.912 | 1.02 / 0.83 |

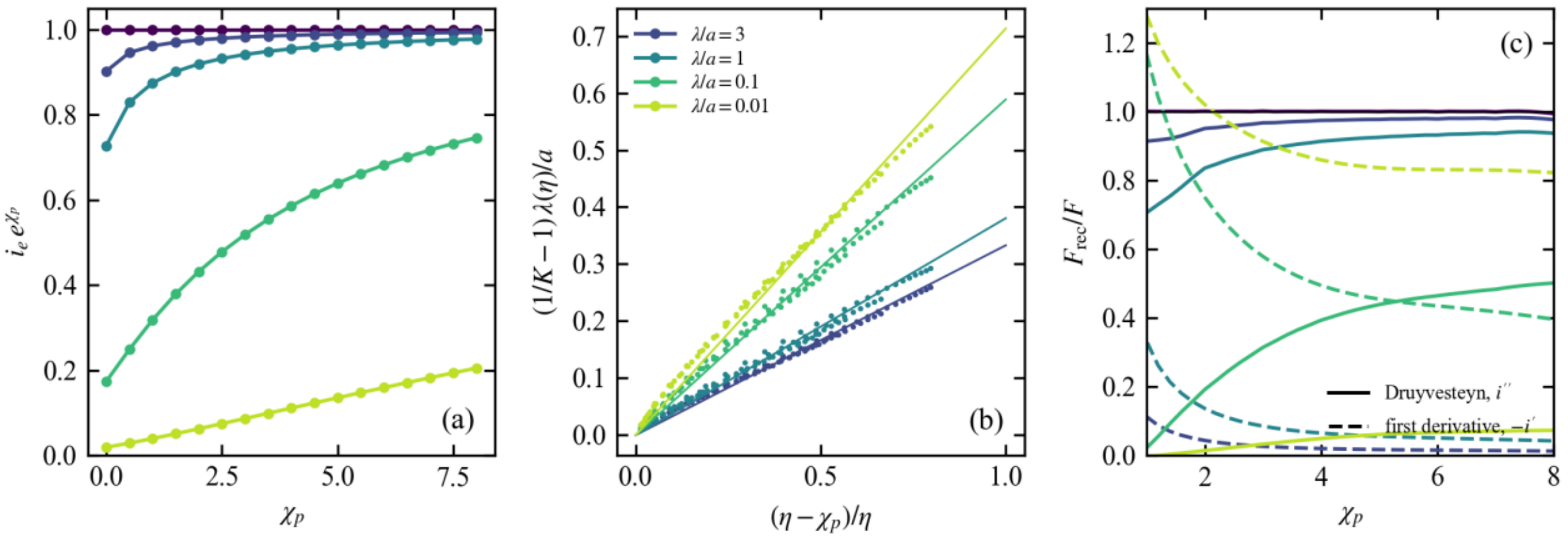

**FIG. 3. Spherical probe with a thin sheath of thickness $0.1a$ and a constant collision frequency, exact kernel (Table III). (a) Maxwellian current over the Boltzmann factor against the bias for the mean free paths shown (top: collisionless). (b) The kernel in the variables of Eq. (7); lines: least-squares fits with the slope $\gamma$. (c) The two-T distribution at four mean free paths recovered from $i''$ (solid) and from $-i'$ with the fitted $\gamma$ (dashed), divided by the true one.**

## C. The inverse problem as a discrete loss

Between the limits, we invert Eq. (4) directly without differentiating the data: the unknown $w = \ln F$ is piecewise linear between energy nodes, and we minimize

$$\mathcal{L}(w) = \Sigma_b r_b^2 + \alpha \|D_2 w\|^2, \quad r_b = [I_b(w) - d_b]/\sigma_b, \tag{12}$$

where $d_b$ are the measured currents at the biases $\chi_b$, $\sigma_b$ are their standard deviations, $I_b(w)$ is the virtual probe, and $D_2$ is the second difference in energy, so that the prior, with the regularization parameter $\alpha$, penalizes the curvature of $\ln F$ (zero for a Maxwellian). We minimize Eq. (12) by the Levenberg-Marquardt method, starting (in the twin experiments) from a Maxwellian at twice the true temperature, reduce $\alpha$ by continuation, and select the largest $\alpha$ with $\chi^2 \leq N_b$, where $\chi^2$ is the first term of Eq. (12) and $N_b$ is the number of biases (the discrepancy principle [39]). The posterior covariance follows from the Gauss-Newton Hessian. Regularized solutions of Eq. (4) with the lumped kernel were obtained in Ref.

[24] and by Golubovskii et al., who chose the regularization parameter by the discrepancy principle and studied the distortion of the EEPF by an error in the plasma potential [40].

In the ODIL formulation [26], the discrete residual of the forward model enters the loss alongside the data misfit, and both are minimized using exact derivatives. When the forward model contains a field solve, we eliminate the field and work in the reduced space: the potential is solved by Newton iterations at each trial $w$, and the gradient of $I_b$ with respect to $w$ comes from one adjoint (transposed) solve per bias.

The curvature prior pulls $\ln F$ toward a straight line where the distribution curves most (at low energy for a kappa distribution), and we therefore also use a prior on the curvature of the local temperature,

$$T(\eta) = -(d \ln F/d\eta)^{-1}, \;\; \mathcal{L}(w) = \Sigma_b r_b^2 + \alpha \|D_2 T(w)\|^2, \tag{13}$$

which is zero for a Maxwellian and for a kappa distribution, whose local temperature is linear in energy [41]. This prior halves the error of the kappa distribution and removes its bias at zero energy (from $-0.27 \ldots -0.37$ to $+0.02 \ldots +0.11$ in $\ln F$).

The kernel is an input of this inverse problem, not an output: each kernel maps a smooth $F$ onto a smooth characteristic one-to-one, so that an error in the kernel goes into $F$ and not into the data misfit. Section IV.C gives the examples, including the plasma potential. The mean free path, its energy dependence, and the energy loss must therefore come from the pressure and the cross sections, and their uncertainty must be propagated.

## D. Kernels in the collisionless, intermediate, diffusion, and fluid regimes

The virtual probe supplies the forward model $I_b(w)$ and its derivatives with the particle transport model chosen according to the regime.

Collisionless electrons. The electron kernel is $\eta - \chi_p$ for any convex probe, and the difficulty is in the ion current contained in the total characteristic. The forward model is the steady Vlasov-Poisson problem solved by the method of characteristics for any $F$, with both species and exact Jacobians of the densities with respect to the potential and to $w$. The inversion then fits the total current from electron collection through the retarding branch into ion saturation.

Intermediate regimes. For $0.01 \lesssim \lambda/a \lesssim 1$ and beyond, the kernel must come from a kinetic solution: integration along orbits for the sphere, and the Fokker-Planck model with the closure of Eq. (6), calibrated with Monte Carlo references, for the other shapes. The discrete model is

$$I_b = \Sigma_k q_{bk} G_b(\eta_k) F(\eta_k), \tag{14}$$

where $q_{bk}$ are quadrature weights. Since the kernel is computed once for each mean free path and field, the model and its Jacobian are matrix products. In a real probe, the potential depends on the electron density, which, with collisions, depends on $F$ and $\lambda$. For given fields, the electron current is linear in $F$, so that the inversion becomes a fixed-point iteration: the fields are solved with the current estimate of $F$, the kernel is built in those fields, the characteristic is inverted, and the procedure is repeated until convergence (three to seven iterations).

Diffusion regime. Below $\lambda \approx 0.01a$, the Fokker-Planck kernel is within a few percent of the orbit kernel at negligible cost, and for a spherical probe it has a closed form through one radial quadrature. Both kernels hold for a mean free path that depends on energy, since the energy groups stay independent for any $\nu_m(v)$.

Energy relaxation and the fluid regime. All kernels above conserve the total energy of an electron between the plasma and the probe, which requires the perturbed region (about $a$ for a sphere and up to the length $L$ for a wire in the diffusion regime) to be small compared with the energy relaxation length of every energy group, $\lambda_\varepsilon = \lambda/(3\delta)^{1/2}$, where $\delta$ is the fraction of energy lost per collision. In argon below the excitation threshold, $\lambda_\varepsilon \approx 110\lambda$; above the threshold, the inelastic relaxation length, of the order of the geometric mean of $\lambda$ and the excitation mean free path, is a few $\lambda$ at a few Torr, and electron–electron collisions shorten the relaxation length further at high density; in molecular gases, it is a few $\lambda$ at the energies of vibrational excitation. When this condition fails, the electron energy relaxes while the electrons diffuse to the probe, and we describe this process by a phenomenological model in the form of a continuum flux in energy

$$\Gamma = -2\pi\delta\nu_m v^3 (h + T_e \partial h/\partial \mathcal{E}), \tag{15}$$

where $h = f_0 - F$ is the perturbation of the isotropic part of the distribution, with $f_0$ in units of $F$. Equation (15) is not the quasi-elastic operator, which balances elastic losses toward the gas temperature against heating by the field; it assumes that the plasma maintains the bulk distribution and relaxes the perturbation toward it, and Section IV.C tests its sensitivity to $\delta$. The steady problem is then a linear elliptic equation in the radius and the energy, in which the current is still linear in $F$; the kernel becomes a full matrix in energy, and one transposed solve per bias gives a row of it. In the limit $a \gg \lambda_\varepsilon$, the electrons near the probe are a fluid with the local distribution, the slope of the retarding branch is distorted (Section II.C), and the characteristic serves mainly to measure the density and to check the distribution that follows from the local field and the cross sections.

# IV. SIMULATION EXAMPLES

## A. Synthetic data: collisionless electrons in the self-consistent field

We first test the method in the case where the Druyvesteyn formula is exact for the electrons, and the only obstacles are the noise and the ion current. The twin experiments use a spherical probe with $T_e/T_i = 10$, argon ions, $a/\lambda_D = 1$ and 10, and 37 biases $\chi_p = -3$–$15$, from electron collection through the retarding branch into ion saturation. The data were generated on a finer model (260 radial nodes and 161 energy nodes) than the inversion uses (200 and 41), with Gaussian noise of standard deviation $\sigma_b = 0.01|I_b| + 10^{-6}$ (drawn independently at each bias, with the current in units of its value at the plasma potential). We inverted a Maxwellian, a kappa distribution with $\kappa = 4$ [41], a bi-Maxwellian with 5 percent at five times the temperature, and two distributions of Darian et al. [42] whose EEPF is not monotone: the Cairns distribution, $F \propto (1 + 4\alpha_C \eta^2)e^{-\eta}$, which has a minimum at $\eta = 0.13$ and a maximum at $\eta = 1.87$ for $\alpha_C = 1$, and the kappa–Cairns distribution with $\kappa = 4$ and $\alpha_C = 1$. The adjoint gradient agrees with finite differences through the full Newton solve to $10^{-9}$–$10^{-11}$, and a complete inversion takes about 4 minutes on a GPU.

**TABLE IV. Collisionless electrons in the self-consistent field of a spherical probe, noise $\sigma_b = 0.01|I_b| + 10^{-6}$: mean $|\Delta ln F|$ of the inversion at the nodes $1 \leq \eta \leq 8$, and of the Druyvesteyn formula at the bias energies $0.5 < \chi_p \leq 8$ from the same noisy data: three-point second difference (non-positive estimates excluded and counted), cubic Savitzky–Golay second derivative with the window of 5–13 points that minimizes the error against the true EEPF, and the same after subtracting a power-law fit of the ion current on $\chi_p \geq 9$; and from noise-free data, without and with this subtraction.**

| $a/\lambda_D$ | EEPF | Inversion | Druyvesteyn, noisy: | smoothed | ion-subtracted, | Druyvesteyn, | noise-free, ion- |
| --- | --- | --- | --- | --- | --- | --- | --- |

| | | | **unsmoothed** | | **smoothed** | **noise-free** | **subtracted** |
|---|---|---|---|---|---|---|---|
| 1 | Maxwellian | 0.00330 | 0.702 (2 of 15 ≤ 0) | 0.204 | 0.211 | 0.105 | 0.0265 |
| 1 | kappa, $\kappa = 4$ | 0.0317 | 0.304 (1 of 15 ≤ 0) | 0.142 | 0.146 | 0.0567 | 0.0629 |
| 1 | bi-Maxwellian | 0.0140 | 0.276 (1 of 15 ≤ 0) | 0.135 | 0.184 | 0.0574 | 0.112 |
| 1 | Cairns, $\alpha_C = 1$ | 0.0301 | 0.273 | 0.0643 | 0.0622 | 0.0135 | 0.0113 |
| 1 | kappa–Cairns, $\kappa = 4$, $\alpha_C = 1$ | 0.0552 | 1.02 (5 of 15 ≤ 0) | 0.128 | 0.0809 | 0.00546 | 0.00546 |
| 10 | Maxwellian | 0.00369 | 0.266 (1 of 15 ≤ 0) | 0.127 | 0.108 | 0.0438 | 0.0177 |
| 10 | kappa, $\kappa = 4$ | 0.0257 | 0.160 | 0.0934 | 0.115 | 0.0298 | 0.0536 |
| 10 | bi-Maxwellian | 0.00827 | 0.380 | 0.0956 | 0.0958 | 0.0292 | 0.0312 |
| 10 | Cairns, $\alpha_C = 1$ | 0.0348 | 0.156 | 0.0560 | 0.0536 | 0.0103 | 0.00795 |
| 10 | kappa–Cairns, $\kappa = 4$, $\alpha_C = 1$ | 0.0519 | 1.04 (5 of 15 ≤ 0) | 0.162 | 0.0844 | 0.0102 | 0.0102 |

Table IV and Fig. 4 show that the inversion is more accurate than the second derivative of the same noisy data in the six cases with a monotone EEPF (three distributions, each at two probe sizes), by factors of 6 to 210 without smoothing and of 3.6 to 62 against the better of the two smoothed baselines. The largest factors are for the Maxwellian, for which the curvature prior in Eq. (12) is exact. Subtracting a power-law fit of the ion saturation current reduces the error of the noise-free Druyvesteyn formula for the Maxwellian (0.105 to 0.026 at $a = \lambda_D$), but not for the kappa and bi-Maxwellian distributions, whose fast electrons still carry current where the ion current is fitted; for the kappa–Cairns distribution, the current has no ion-saturation branch in the bias range. The weakest point is the kappa distribution at $\eta = 0$, underpredicted by a factor of 1.3 with the prior of Eq. (12); Eq. (13) removes about two-thirds of this error. For the two distributions with a maximum of the EEPF, the inversion is 4–20 times more accurate than the unsmoothed formula and 1.5–2.1 times more accurate than the better smoothed baseline, but the prior fills the minimum of the Cairns EEPF below $\eta = 1$, and the Druyvesteyn formula applied to noise-free data is more accurate there (SM, Sec. S4).

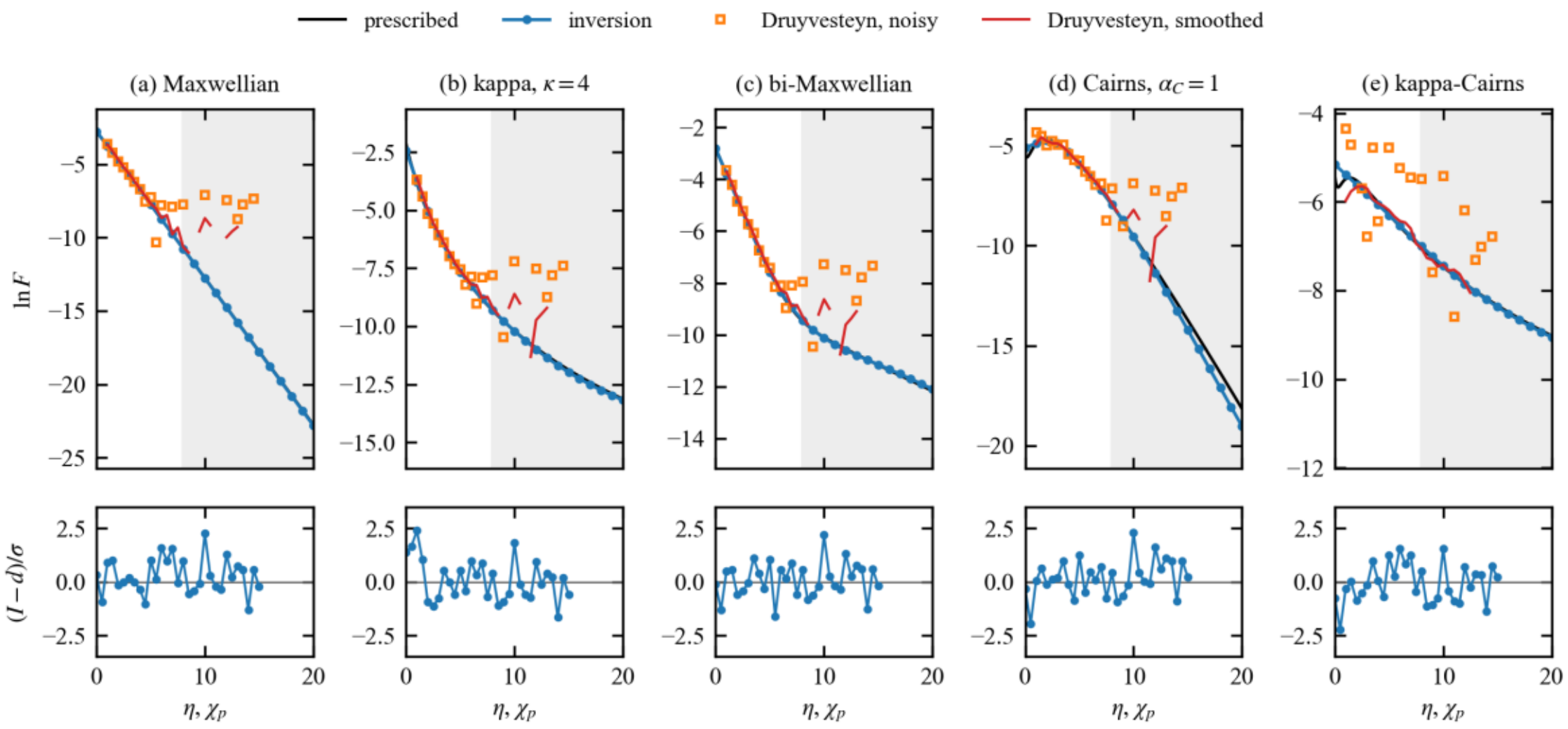

**FIG. 4. Collisionless twin experiments for a spherical probe at $a/\lambda_D = 1$ for the five distributions of Table IV. Top: ln $F$ prescribed (black), recovered by the inversion (blue, energy nodes), and the Druyvesteyn formula applied to the same noisy data, unsmoothed (squares) and with the best Savitzky–Golay smoothing (red); points with $F \leq 0$ or off scale are not shown, and the grey band, $\eta > 8$, is outside the error metric of Table IV. Bottom: normalized data residuals of the inversion.**

## B. Synthetic data: the intermediate regimes

With collisions, we inverted the retarding branch ($\chi_b = 0$–8, 33, or 17 biases, Gaussian noise with $\sigma_b = 0.01 i_b$) for the Maxwellian, the kappa distribution, and the two-T distribution of Eq. (11). To keep the data and the model independent, the data were always generated with a finer kernel than that used in the inversion (twice the radial cells and more quadrature nodes, or an independent grid extrapolation). The reference methods are the Druyvesteyn formula and the first-derivative formula with the fitted sink parameter, both from a cubic spline of $ln\, i$, and the inversion of the same data with the collisionless kernel. The derivative formulas are applied to noise-free data, so the errors in Table V are due to the kernel and not to the noise or its smoothing. Table V collects the results for the sphere with the orbit and Fokker-Planck kernels and for a long probe (an ellipsoid with $c/a = 10$, $a = \lambda_D$, and $T_i/T_e = 0.1$ in the fluid model) with the two-dimensional Fokker-Planck kernel.

**TABLE V. Inversion with the full kernel, 1 percent noise: mean $|\Delta ln\, F|$ on $0.5 \leq \eta \leq 7.5$ for three distributions; for the two-T distribution also the derivative formulas on noise-free data and the inversion of the same noisy data with the collisionless kernel. Sphere: thin screened sheath; FP: Fokker-Planck kernel.**

| Probe | $\lambda/a$ | Kernel | Maxwellian | kappa | two-T | two-T: Druyvesteyn | two-T: first derivative | two-T: collisionless kernel |
| --- | --- | --- | --- | --- | --- | --- | --- | --- |
| sphere | 3 | orbit | 0.003 | 0.023 | 0.006 | 0.047 | 3.58 | 0.056 |
| sphere | 1 | orbit | 0.011 | 0.144[a] | 0.012 | 0.165 | 2.42 | 0.163 |
| sphere | 0.3 | orbit | 0.005 | 0.029 | 0.006 | 0.524 | 1.29 | 0.663 |
| sphere | 0.1 | orbit | 0.017 | 0.040 | 0.011 | 1.21 | 0.609 | 1.82 |
| sphere | 0.03 | orbit | 0.008 | 0.029 | 0.009 | 2.13 | 0.282 | 3.13 |
| sphere | 0.01 | orbit | 0.014 | 0.065 | 0.041 | 3.23 | 0.175 | 3.99 |
| sphere | 0.001 | FP | 0.004 | 0.069 | 0.040 | 5.52 | 0.132 | – |
| long probe | 0.3 | FP 2D | 0.003 | 0.023 | 0.008 | 1.39 | 0.578 | 1.38 |

[a] The discrepancy principle narrowly rejects the two stiffest priors (errors 0.015 and 0.012); allowing two standard deviations of $\chi^2$ selects the first of them.

Over three orders of magnitude of the mean free path, the inversion recovers $\ln F$ to a mean error of 0.003–0.07 (except for the case in the footnote), and a Maxwellian comes back with the temperature 0.992–1.004; Fig. 5 shows the two-T case. With 1 percent noise, the second derivative of the same data fails at every mean free path (mean error 0.4–1.3, with up to half of the estimates non-positive). At $\lambda \leq 0.1a$, the first derivative of noise-free data is still 3–55 times less accurate than the inversion of noisy data. At $\lambda = 0.01a$, the recovery is limited by the accuracy of the orbit kernel and not by the noise (a kernel error of 2 percent increases the error of $\ln F$ by a factor of 2.5–3), and at shorter mean free paths the Fokker-Planck kernel takes over; coupled to the self-consistent field of a sphere, the fixed point converges in five iterations to the same error as with a prescribed potential (SM, Sec. S4).

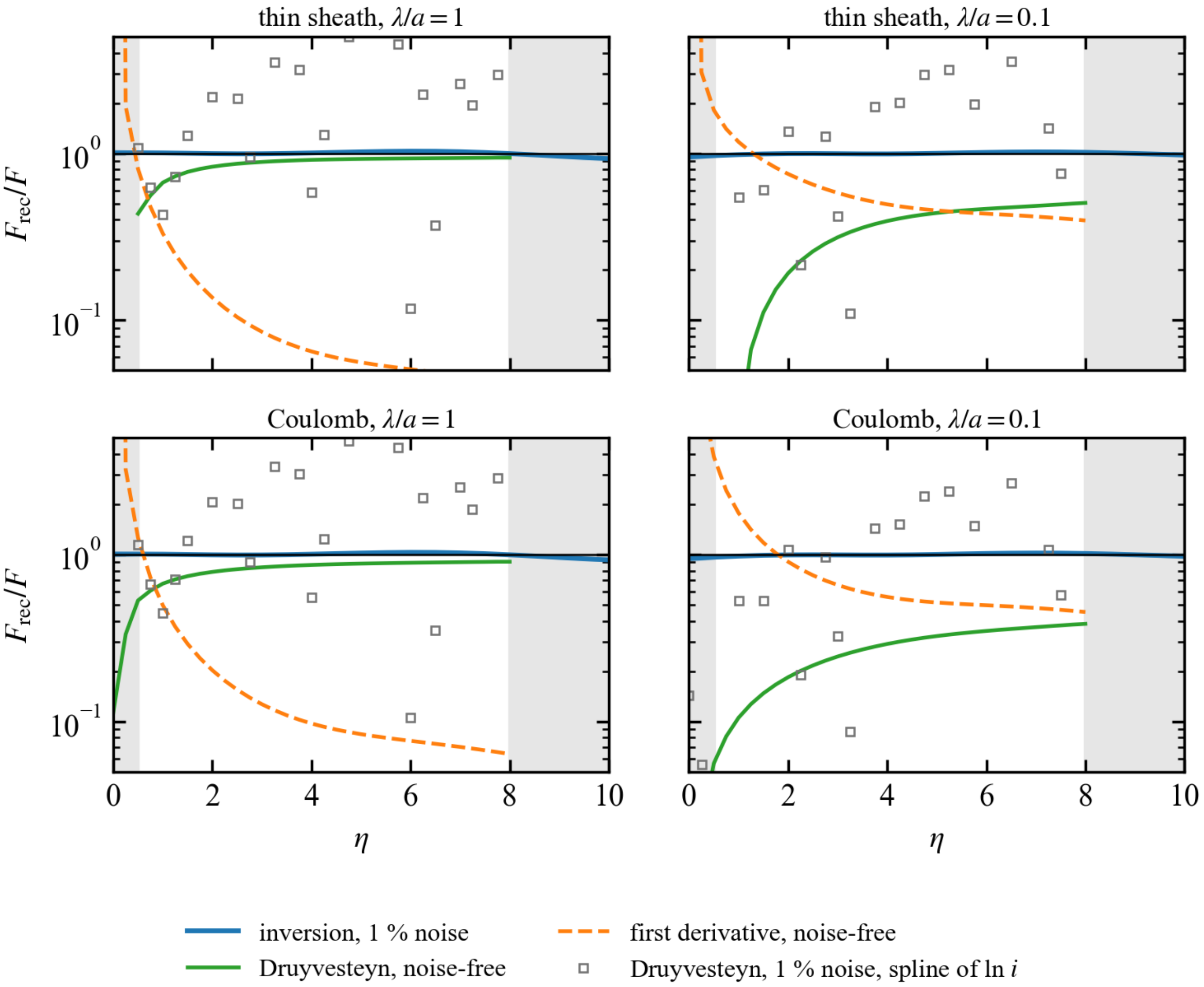

**FIG. 5. Recovered over true EEPF for the two-T distribution of Eq. (11), spherical probe: thin sheath (top) and Coulomb potential (bottom) at $\lambda/a = 1$ and 0.1 ($\lambda/a = 3$ and 0.3 in the SM, Fig. S6). Blue: inversion with the full kernel, 1 percent noise, with one posterior standard deviation; green: Druyvesteyn formula, noise-free; orange dashed: first-derivative**

**formula, noise-free; grey squares: Druyvesteyn formula from a cubic spline of ln $i$, 1 percent noise. Grey bands: energies outside the biases.**

For the long probe (Fig. 6), the derivative formulas fail on noise-free data already at $\lambda = 0.3a$, with the Druyvesteyn formula giving the two-T distribution 0.20 and 0.40 of the true one at $\eta = 2$ and 6, because the sink parameter of this probe (5.9) is 2.4 times that of a sphere of the same radius. The inversion with the Fokker-Planck kernel recovers $ln\,F$ to 0.003–0.023 and the density within 1.8 percent. Over ten further noise realizations, the mean error is 0.013–0.025, and the trace of the resolution matrix is 4.4–5.7.

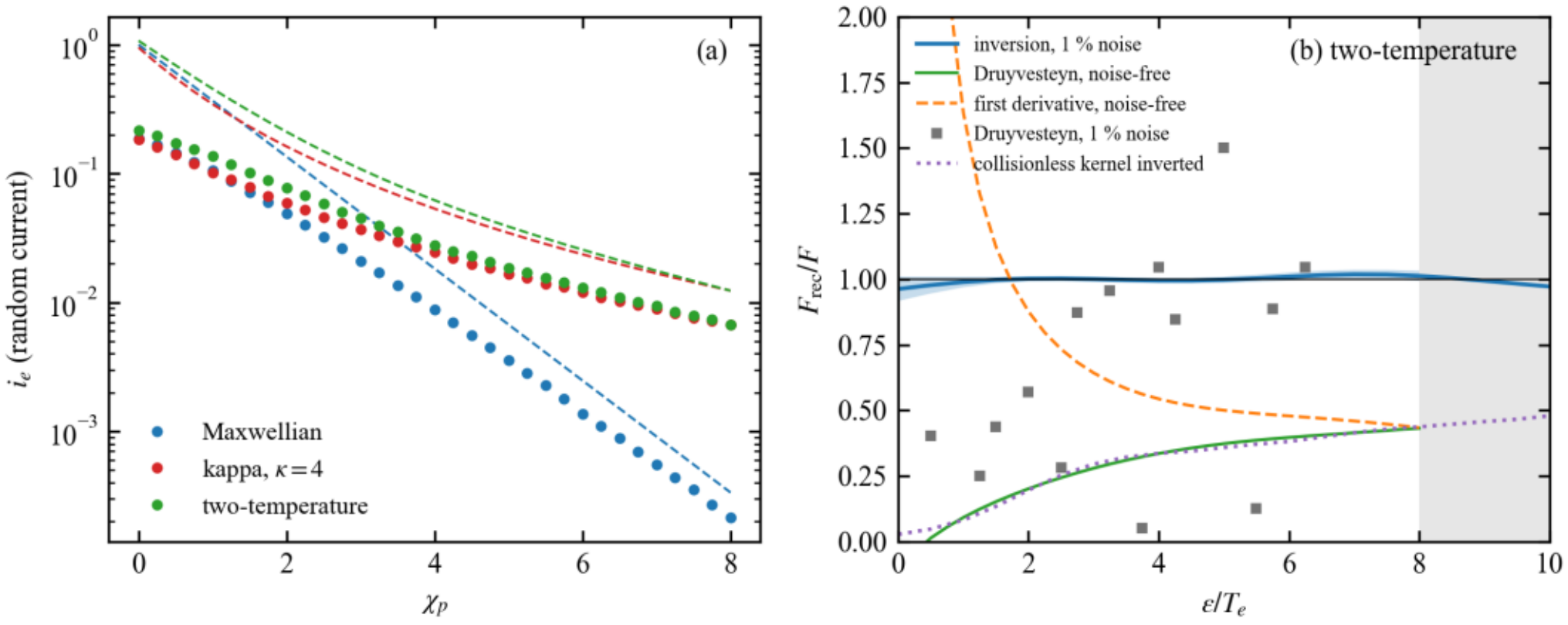

**FIG. 6. Inverse problem for the long probe of Table V at $\lambda = 0.3a$. (a) Twin data with 1 percent noise (points) and the collisionless current of the same EEPFs (dashed). (b) Two-temperature EEPF recovered over the true one, with the colors of Fig. 5; purple dotted: inversion with the collisionless kernel, which coincides with the noise-free Druyvesteyn result. Grey band: energies above the largest bias.**

## C. What the characteristic does not determine

The collisionless kernel fits collisional data with $\chi^2 \leq N_b$ and returns the Druyvesteyn error (last column of Table V). Data computed with $\lambda = a$ and inverted with the kernels of $3a$ and $0.3a$ are fitted equally well and give errors of 0.13 and 0.45. Data computed with a constant mean free path and inverted with the kernel of a constant collision frequency give an error of 0.43, and the recovered distribution falls by about 40 percent between $\eta = 0$ and 6. An energy-conserving kernel applied to data with energy relaxation at $a = \lambda_\varepsilon$ returns the density 0.64–0.79 and the mean energy 1.30–1.54 times the true ones, while the energy-coupled kernel of Eq. (15) recovers the distribution as well as without relaxation (error 0.015–0.025 for $a/\lambda_\varepsilon$ up to 10). At $a = 10\lambda_\varepsilon$, the energy-conserving kernel returns a density of 0.31–0.58 and a mean energy 1.7–3.2 times the true values. When the loss fraction $\delta$ is wrong by a factor of 2, the error of the energy-coupled kernel rises to 0.035–0.085, while the density and the mean energy stay within 7 percent. In all these cases, $\chi^2$ does not show which kernel is correct.

The same holds for estimates of the sink parameter from the characteristic itself, since the estimator of Refs. [43,44], built from the ratio of the first and second derivatives of one characteristic, returns the same values, to two digits, for a collisional characteristic and for the collisionless characteristic of the same EEPF, for which the sink parameter is zero (SM, Fig. S4). The ratio of the derivatives carries the slope of the characteristic and no information on the sink. The plasma potential is a further input that the retarding branch of the characteristic does not determine. In a collisionless twin with 1 percent noise, a plasma potential misplaced by $\pm 0.1T_e$ and $\pm 0.2T_e$ multiplies the recovered EEPF almost uniformly by $e^{-s}$, where $s$ is the offset in units of $T_e$, so that the density changes by 8–11 and 16–22 percent and the mean energy by at most 3 percent, while the fit is as good ($\chi^2/N_b = 0.78$–$0.84$). This agrees with the shift in the recovered energy distribution found for the lumped kernel by Golubovskii et al. [40], since a shift of a nearly exponential EEPF is a constant factor. The prior, not the offset, limits the resolution at low energy: a Maxwellian depleted by 60 percent at zero energy over $0.7T_e$ is recovered within 1 percent from $T_e$ upward, but 1.33 and 1.85 times too high at $0.25T_e$ and at zero energy, where the prior fills the depletion. Features narrower than about $T_e$ near the plasma potential are therefore below the resolution of a characteristic with 1 percent noise.

## D. Measured CVC of a collisionless probe: argon at 1 mTorr

The first measured example is the CVC of a cylindrical probe in the positive column of an argon DC discharge at 1 mTorr and 1 A [45]: the electron current $J_e$ looks exponential over three decades, while the EEPF obtained from its second derivative is strongly non-Maxwellian. We digitized the total current, its electron part, and the EEPF from the vector graphics of Ref. [45]. The probe is a wire with $a = 50$ μm and $L = 6$ mm, so that $a/\lambda_D = 0.23$ and $L/\lambda_D = 28$, and since the mean free paths exceed 10 cm, the probe is collisionless. Since the noise of the data is not given, we took $\sigma$ equal to 2 percent of $J_e$ (the accuracy of our reading of the published figure).

A Maxwellian does not fit the electron current [Fig. 7(a)], and the best fit leaves systematic residuals between −16 and +14 percent and $\chi^2/N_b = 17$, a deviation that is hard to see on a logarithmic scale over three decades. The inversion fits the data ($\chi^2/N_b = 0.14$–0.57) and returns the non-Maxwellian EEPF of Ref. [45] [Fig. 7(b)]: on 1–25 eV, after rescaling by the factor 1.19 found below, the two differ by 0.05–0.08 in $\ln F$ on average, and the mean energy is 9.9–10.2 eV compared to 9.90 eV. The data thus confirm the conclusion of Ref. [45]: $J_e$ determines a non-Maxwellian distribution whose slope steepens above the excitation threshold. The published EEPF integrated with the same kernel gives ~1.2 times the measured $J_e$ at every bias, so its normalization is 20 percent higher than the current implies. The exception is the low-energy peak of the published EEPF near 2 eV, which the inversion does not reproduce. A twin test shows that a peak 2 eV wide at the plasma potential changes $J_e$ by less than a smooth fit can distinguish, even at 0.1 percent noise. Its existence rests on the second derivative near the plasma potential, where the Druyvesteyn formula is most sensitive to the noise and to the choice of the plasma potential. Moving the plasma potential of the inversion by 0.66 and 1.3 V ($0.1$ and $0.2T_e$, with $T_e = 6.6$ eV) changes the density by 8–9 and 16–18 percent and the mean energy by at most 3 percent, with $\chi^2/N_b = 0.18$–0.25, so the characteristic does not fix the plasma potential either, while the shape of the EEPF above 1 eV stays within 3 percent.

The other parts of this CVC test the virtual probe of the cylinder [Fig. 7(c) and SM, Fig. S5]. The retarding electron current is reproduced by the collisionless kernel applied to the EEPF up to 30 V, above which the measured distribution is anisotropic [45]. At 4 V above the plasma potential, the measured current is 1.49 times its value at the plasma potential, between 1.36 for the infinite cylinder and 1.54 for the sphere, as expected for a wire 28 Debye lengths long. The ion current is far from the orbital theory, since, in units of the random ion current at $T_e = 6.6$ eV and $n = 7.9 \times 10^9$ $cm^{-3}$, it is 22, 25, and 26 at 20, 30, and 40 V below the plasma potential, while the orbital-motion current of the infinite cylinder is 2.0, 2.4, and 2.8. The radial-motion solution for the cylinder with the same $a/\lambda_D$ gives 16, 20, and 23 with no adjusted parameter, 27, 20, and 12 percent below the measurement. The measured ion current is thus closest to the radial-motion limit, although the ion mean free path is tens of times longer than the sheath. A possible reason, which we have not tested, is that in a positive column the ions are born throughout the plasma, and an ion born inside the presheath of the probe has little angular momentum about the wire; the axial drift of the ions may also contribute. Here the ion current is compared with the models and is not part of the inversion. Interpreted with the orbital formula, the measured ion current would give a density ten times too high, as reported for wire probes in discharges [21].

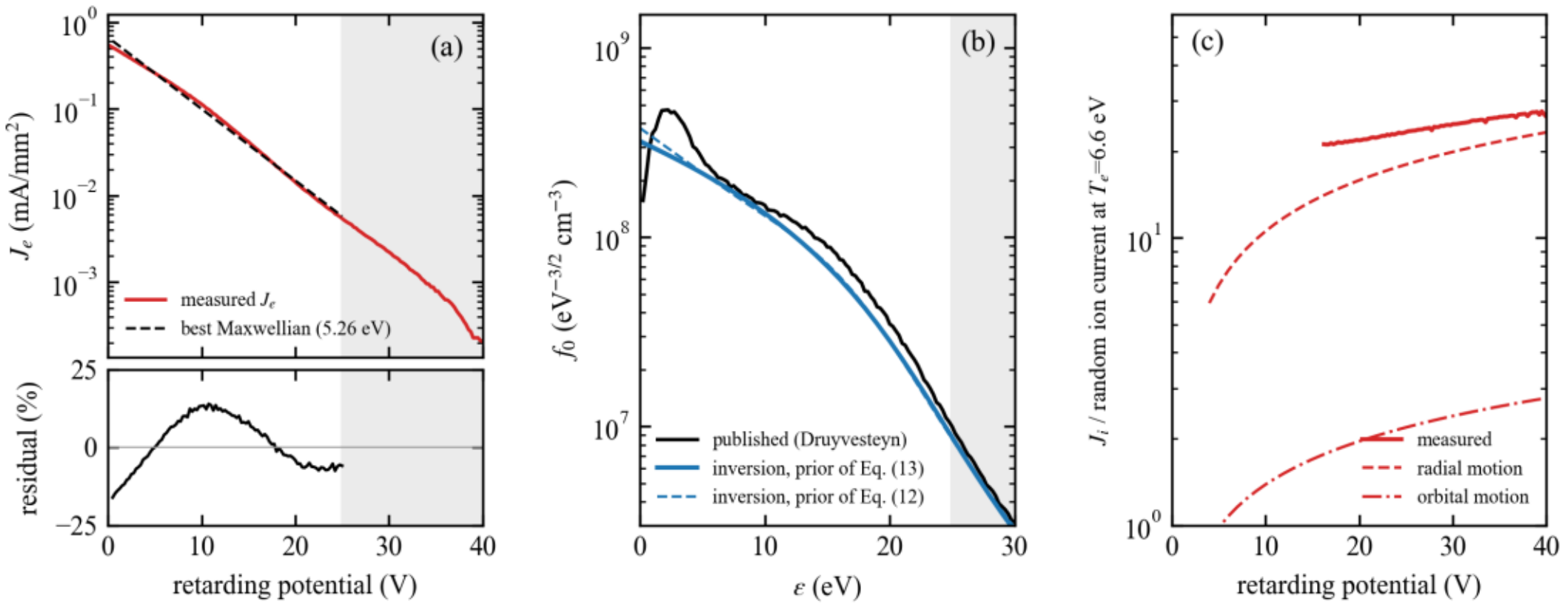

**FIG. 7. Cylindrical probe in the argon positive column at 1 mTorr and 1 A [45]. (a) Electron current density (red), the best Maxwellian (dashed), and its residual (lower panel); grey: not fitted. (b) EEPF recovered from $J_e$ with the prior of Eq. (13) (one posterior standard deviation shaded) and of Eq. (12) (dashed), and the published EEPF [45], unscaled. (c) Ion current in units of the random ion current: measured (solid), radial-motion solution of the cylinder (dashed), and orbital-motion limit (dash-dotted).**

## E. Published EEPFs in the transition range: argon CCP at 0.1–3 Torr

The second example is the pressure scan of the EEPF in the center of a symmetric argon capacitively coupled plasma (CCP) at 13.56 MHz [46,47], measured with a wire of $a = 38$ μm and $L = 6.3$ mm. With the momentum-transfer cross section of argon [48], $\lambda/a$ at 3 eV falls from 199 at 0.1 Torr to 20, 10, and 7 at 1, 2, and 3 Torr. Because the sink parameter of this wire carries the logarithm $ln(L/a) \approx 5$, the probe moves from free flight into the transition range over this pressure scan, while the measured EEPF changes from a bi-Maxwellian to a convex shape that falls toward zero energy. The published EEPF is the second derivative of the measured characteristic, so the collisionless kernel applied to it returns that characteristic. We computed it at 44 biases, assigned it an uncertainty of 1 percent of the current without drawing noise, and inverted it twice with the prior of Eq. (13): first with the collisionless kernel and then with the wire kernel. The inputs of the latter are the probe dimensions, the cross section, and the density and temperature of the published EEPF, which give $a/\lambda_D = 0.22$–0.24 at 1–3 Torr. In the range 3–10 eV, the collisionless inversion returns the published EEPF within 6 percent (2 percent on average), but not its fall toward zero energy, which the characteristic with this uncertainty does not resolve [Fig. 8(a)], and its density is 8–9 percent above the published one. Table VI therefore compares the two inversions of the same data, which isolates the kernel.

**TABLE VI. Collisional correction of the EEPFs of the argon CCP [46,47] with the kernel of the wire: ratios of the inversion with the wire kernel to that with the collisionless kernel (subscript D). Ranges are for the closure constants $Kn_0 = 0.4$ and 1.37. Lumped kernel: Eq. (7) with $\beta = 2$ and $\Psi = \gamma\,(a/\lambda)\,\ln(\pi L/4a)$ with $\gamma = 0.3$–3/4.**

| $p$ (Torr) | $\lambda/a$ at 3 eV | $n/n_D$, $Kn_0 = 0.4$ | $n/n_D$, $Kn_0 = 1.37$ | $\langle\varepsilon\rangle/\langle\varepsilon\rangle_D$ | $F/F_D$ at 1 eV | $n/n_D$, lumped kernel |
| --- | --- | --- | --- | --- | --- | --- |
| 0.1 | 199 | 1.00 | 0.99 | 1.01–1.02 | 1.00 | 1.00–1.01 |
| 1 | 20 | 1.30 | 1.26 | 0.96–0.97 | 1.35–1.39 | 1.13–1.32 |
| 2 | 10 | 1.56 | 1.51 | 0.93 | 1.78–1.85 | 1.24–1.57 |
| 3 | 7 | 1.80 | 1.73 | 0.91 | 2.16–2.26 | 1.37–1.84 |

Table VI and Fig. 8(a,b) show that at 0.1 Torr the correction is below 2 percent and the bi-Maxwellian EEPF of Ref. [46] stands above 2 eV, while its cold group is not resolved by biases from 0.25 V with a 1 percent uncertainty. The correction is not small at 1–3 Torr, where the density rises by 26–30, 51–56, and 73–80 percent at 1, 2, and 3 Torr, the mean energy falls by 3–9 percent, and the EEPF at 1 eV rises 1.35–2.26 times, while the convex shape at 4–10 eV survives. The lumped kernel with a constant geometric factor brackets the density correction only as 13–84 percent. With the area and the capacitance of the actual wire, this spread shrinks to a few percent, and the remaining uncertainty is that of the model, about 5 percent in the current. The fall of the published EEPF toward zero energy at 1–3 Torr lies below the characteristic resolution. Relative to the published density, which includes this fall, the density with the wire kernel is larger by a factor of 1.37–1.41, 1.64–1.69, and 1.87–1.94 at 1, 2, and 3 Torr. The rounding of the measured second derivative near the plasma potential is usually attributed to wall-sheath resistance [2], and collisions in the perturbed region may add to it.

These numbers correct published EEPFs; they are not an inversion of a measured characteristic, which was not available, and they predict what probes of different radii in the same plasma would show; no independent measurement of the density in these discharges is available to test them yet. Four checks at 3 Torr support them. First, the sink parameter of the wire with the argon cross section is 0.01 at 0.25 eV, near the Ramsauer minimum, 0.18 at 1 eV, 0.54 at 3 eV, and 1.9 at 10 eV [Fig. 8(c)], so the rise of the EEPF at 1 eV is not local: with collisions removed below 2 and 4 eV, the EEPF at 1 eV still rises 2.14 and 1.57 times, against 2.26 with all collisions. The current at a bias includes all faster electrons, and correcting for their losses changes the curvature of the characteristic at low bias. Fixing the mean free path at its value at 3 eV gives 1.63 instead of 1.80 for the density, so the energy dependence of the cross section contributes about a fifth of the density correction. Second, the kernel rebuilt with the density and temperature of the corrected EEPF ($a/\lambda_D = 0.37$ instead of 0.24, and $T_e$, two-thirds of the mean energy, 2.55 instead of 2.99 eV) gives the same corrections to three digits. Third, averaging the characteristic over an oscillation of the plasma potential with an amplitude of 0.1–0.5 $T_e/e$ changes the density correction by 0.1–2.0 percent. Fourth, a series resistance with $I_0R = 0.1$ and 0.3 $T_e/e$, where $I_0$ is the current at the plasma potential, lowers the density of the collisionless inversion by 8 and 19 percent but changes the correction by less than 1 percent, while the correction at 1 eV grows from 2.26 to 2.94. The density correction is thus robust, while the EEPF below 2 eV depends on the instrument, as it does for the Druyvesteyn formula. Above the excitation threshold, the inelastic relaxation length at 3 Torr (a few mean free paths, about 1 mm) is shorter than the wire, so the correction is limited to lower energies. Below the threshold, where the electrons gain energy from the field and lose it in elastic collisions, the EEPF of a spatially uniform plasma without sources or sinks of slow electrons falls monotonically with energy [27,28]. Its fall toward zero energy in the published data is therefore most likely a measurement artifact, whose cause the characteristic cannot identify.

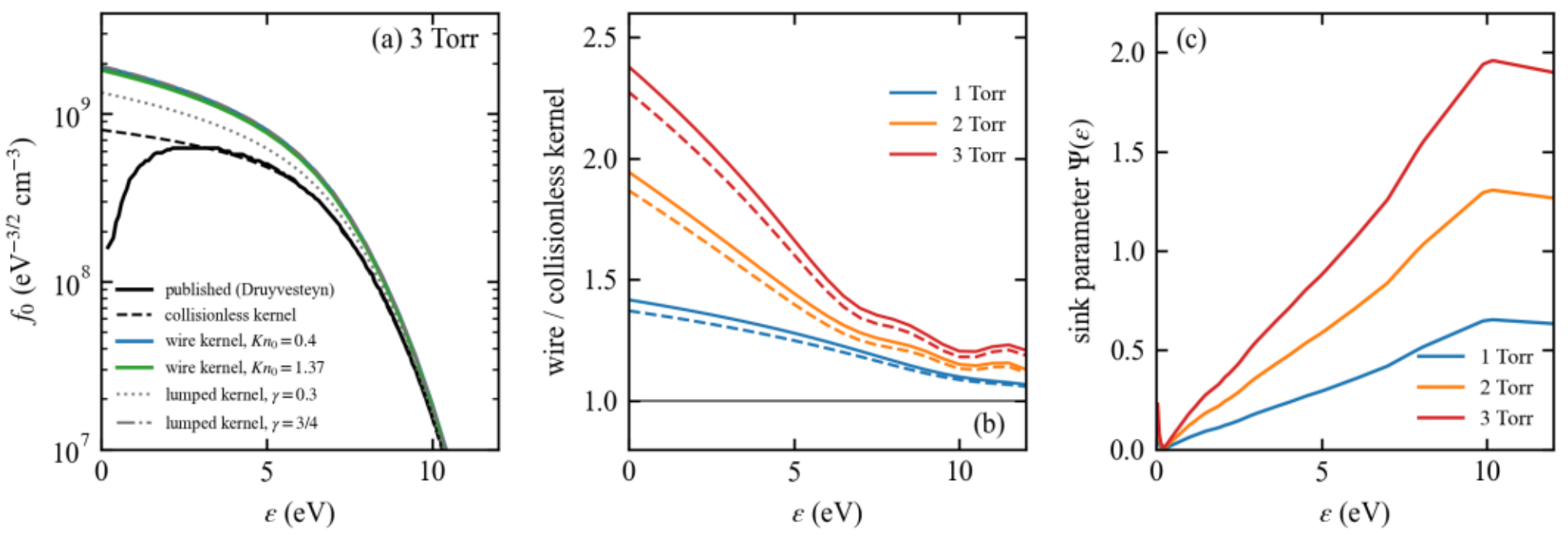

**FIG. 8. (a) EEPF of the argon CCP at 3 Torr [46,47]: published (Druyvesteyn, solid black); inverted with the collisionless kernel (dashed black), with the kernel of the wire ($Kn_0 = 0.4$ and 1.37, one posterior standard deviation shaded) and with the lumped kernel ($\gamma = 0.3$ and 3/4; the latter nearly coincides with the wire kernel). (b) Ratio of the inversions with the wire kernel and with the collisionless kernel at 1, 2, and 3 Torr ($Kn_0 = 0.4$ solid, 1.37 dashed). (c) Sink parameter of the wire with the momentum-transfer cross section of argon at 1, 2, and 3 Torr.**

The kernel of the wire also gives the pressure limit of the Druyvesteyn method. For a Maxwellian plasma with $T_e = 3$ eV in argon, the Druyvesteyn formula applied to a noise-free characteristic underestimates the density by 10 percent at 0.30–0.41 Torr for a wire of radius 50 μm and length 3–10 mm, and at 0.51–0.67 Torr for 25 μm. At the limit $\lambda = 0.75a \ln(\pi L/4a)$ quoted for the Druyvesteyn formula [2], the current at the plasma potential is 0.54–0.55 of the collisionless one, and the Druyvesteyn density is 0.43–0.44 of the true one. Figure 9 summarizes the sink effect of a wire: the deficit of the current at the plasma potential from the Monte Carlo method and from the models, the retarding branch in the field of a thin wire, and the pressure of the 10 percent error against the wire radius, which falls roughly as $a^{-0.7}$. Measurements in inductive discharges at 2–10 mTorr [49,50] lie two orders of magnitude below this boundary, while the CCP measurements at 1–3 Torr [46,47] and the case in Ref. [43] at 2 Torr lie above it.

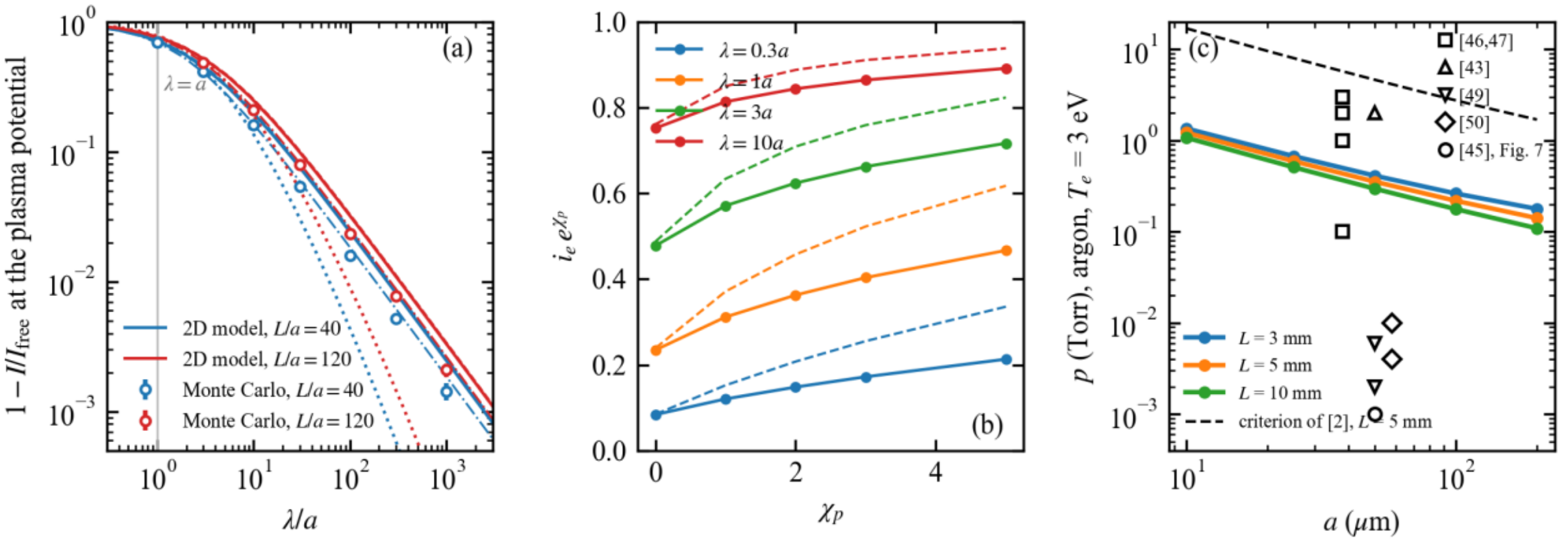

**FIG. 9. The sink effect of a wire. (a) Deficit of the electron current at the plasma potential for a constant mean free path: Monte Carlo for a wire with flat ends (circles, two standard deviations), the two-dimensional Fokker-Planck model (solid), Eq. (7) with $Kn_0 = 1.37$ (dash-dotted), the lumped kernel with $\ln(\pi L/4a)$ (dashed) and with the cutoff that contains the mean free path, $\ln[1 + 2L/(a + \lambda)]$ [32] (dotted); blue: $L/a = 40$; red: 120. (b) Retarding current over the collisionless one for $L/a = 120$ and $a = 0.2\lambda_D$: Fokker-Planck model in the field of the fluid model (solid) and Eq. (7) (dashed). (c) Pressure at which the Druyvesteyn density of a Maxwellian plasma is 10 percent low, against the wire radius, with the probes and pressures of Refs. [43,45–47,49,50] (circle: the probe of Fig. 7); dashed: the criterion of Ref. [2] for $L = 5$ mm.**

# V. DISCUSSION

Relation to earlier work. The kinetic theory of the collisional probe [12–14,24] writes the electron current as an integral of the EEPF with the lumped kernel of Eq. (7), derived for a thin sheath and, for a cylinder, containing a sink parameter with a cutoff. The present work keeps the integral form of Eq. (4) but computes the kernel from kinetic solutions in the field of the actual probe; in the twin experiments, it fits the total current with the ions in the model, while the measured examples of Section IV use published electron currents. As in Ref. [40], the regularization parameter follows from the noise, and the recovered EEPF also carries a posterior uncertainty.

Spatial and temporal resolution. The probe averages over the region it perturbs (the sheath and the presheath in free flight, and a few probe radii, or up to the length of a wire, in the transition and diffusion regimes), and this region, not the energy relaxation length, sets the spatial resolution. When $\lambda_\varepsilon$ exceeds the plasma size, the EEPF expressed in total energy is the same at every position below the first excitation threshold [27,28], but not above it or in spatially periodic fields such as striations; below the threshold, a spatial scan then resolves the plasma potential rather than a change of $F$. The response time of the probe is that of the sheath and the perturbed region: tens of ion plasma periods for the sheath, and the diffusion time $(a/\lambda)^2/\nu_m$ for electrons in the collisional regime.

Use in experiments. A characteristic recorded with its noise, together with the probe dimensions and the gas pressure, can be inverted without differentiation. The second derivative then serves to check the EEPF in the free-flight regime and to locate the plasma potential at its zero [2]. Since the retarding branch does not determine the plasma potential (Section IV.C), this estimate is an input to the inversion, and it is shifted when the knee of the characteristic is rounded by smoothing, plasma-potential oscillations, circuit resistance, or collisions [2]. An error of $0.1T_e$ changes the density by about 10 percent and hardly changes the shape of the EEPF. An independent measurement (e.g., with an emissive probe) reduces this error, and a fit that includes the electron-saturation branch may reduce it if the model of this branch is accurate.

Limits. The characteristic does not determine the kernel (Section IV.C), so the result is only as good as the model of the perturbed region and the cross sections. The closure constant of the Fokker-Planck model depends on the far field (0.4 with the outer surface at $10a$ and 1.37 in an open plasma). Energy relaxation was treated with the phenomenological model of Eq. (15); discrete inelastic losses add off-diagonal bands to the kernel, which we have not tested. The measured examples use characteristics reconstructed from published figures, and three kinds of data would complete the validation: (i) the measured current itself, from electron saturation into ion saturation, in absolute units and with its noise; (ii) the same plasma measured with probes of different radii, at a pressure where the thin probe is collisionless, and the thick one is not [51]; and (iii) a plasma whose EEPF carries markers at known energies, such as the fast electrons of Penning ionization in a helium afterglow [51]. Measured characteristics of spherical probes in the transition range would test the exact kernel without the uncertainty of the wire; Ref. [31] computed this kernel by a Monte Carlo method, and Ref. [52] measured EEPFs in the diffusion regime.

Molecular gases. Vibrational and rotational excitation shorten the energy relaxation length to a few mean free paths at the resonance energies, so that the energy-conserving kernel fails long before the diffusion regime is reached, and neither derivative formula applies above a few Torr. The virtual probe then needs an energy-coupled kernel with measured cross sections, including discrete losses and superelastic collisions; negative ions also change the ion branch and the sheath.

Anisotropic distributions. Only a one-sided planar probe gives the directed part $f_1$ [37,38,53]. Three or four orientations suffice for drifts up to the thermal velocity, and a guard ring is needed for $f_1$ but not for $f_0$; collisions exaggerate the measured anisotropy (by a factor of 8 for a disk at $\lambda = 0.1a$ in a density gradient; SM, Sec. S3).

Magnetized plasmas. In a magnetic field, the first-derivative formulas for probes parallel and perpendicular to the field rest on the lumped kernel of Eq. (7) [14,54], and an exact kernel for a sphere is an axisymmetric problem within reach of the adaptive kinetic solvers of the PAMAR framework [8,25].

Swept and fixed-bias probes. The method is intended for swept probes that record the characteristic, whether the aim is the EEPF itself or the density and temperature obtained from it. Triple probes [55] and other fixed-bias probes, used mainly for time-resolved measurements of the temperature and density in transient plasmas, do not record the characteristic needed for the inversion. The steady-state kernels computed here apply to them only when the plasma changes slowly compared with the response time of the perturbed region given above.

Future work. The tests should be extended to distributions with narrow peaks (superelastic and Penning electrons [51]) and several temperatures [46,47], and the noise model should be extended to the bias step, plasma-potential oscillations, and the probe circuit [2]. Probes of different radii in the same plasma [51] would test the kernel independently of the model; we will report a joint inversion of such characteristics separately.

# VI. CONCLUSIONS

A Langmuir probe does not measure the electron distribution directly. It measures a current, which is an integral of the distribution with a kernel determined by electron transport through the region perturbed by the probe. We computed this kernel using virtual probes (kinetic simulations of the perturbed region built from the hierarchy of models in the PAMAR framework) and treated EEPF recovery as an inverse problem with a computed forward model.

The two classical formulas are the limits of this problem. When electrons reach the probe in free flight, the kernel is the same for every convex probe, and the EEPF is the second derivative of the current; when they diffuse to the probe, the EEPF is carried by the first derivative. For a sphere, neither formula was adequate for $0.01 \lesssim \lambda/a \lesssim 1$, where the second derivative overestimated the temperature of a Maxwellian by 3 percent at $\lambda = a$ and by 31 percent at $\lambda = 0.1a$. For a wire, this range moved to longer mean free paths (at $\lambda = 3a$, an infinite cylinder lost 12 percent of the collisionless current and a sphere 4 percent), since the sink by a wire is set by its area and capacitance, and its perturbation extends over its length. In the transition range, the kernel depends on the field around the probe, and the lumped kernel of collisional probe theory was accurate (to 4–7 percent) only for a thin sheath.

Fitting the virtual probe to the characteristic recovered the EEPF across the transition without differentiating the data. With 1 percent noise, the mean error of $\ln F$ was 0.003–0.07 over three orders of magnitude of the mean free path. However, the characteristic does not determine its own kernel. Kernels with a mean free path wrong by a factor of 3 or with a wrong energy dependence fitted the same data within the noise and returned $\ln F$ with errors of 0.13–0.45, and a plasma potential misplaced by $0.1T_e$ changed the density by 8–11 percent while keeping the fit quality the same. The fit quality therefore says nothing about the correctness of the transport model. The kernel depends on gas pressure, the cross sections, and the geometry, and its uncertainty must be propagated into the result.

For published data in argon, the electron current of a collisionless wire probe at 1 mTorr was not fitted by a Maxwellian (residuals up to 16 percent), and the inversion reproduced the non-Maxwellian EEPF obtained by differentiation, except for its low-energy peak, which the current does not resolve. In a capacitive discharge at 1–3 Torr, the wire kernel raised the density by 26–80 percent compared to the collisionless kernel. For a wire of radius 50 μm in argon at $T_e = 3$ eV, the second-derivative formula underestimates the density by 10 percent already at 0.30–0.41 Torr. Measurements with probes of different radii in the same plasma would test this prediction. Since the forward model is a simulation with exact derivatives, the approach can be extended to molecular gases, magnetized plasmas, and anisotropic distributions, for which no closed formula connects the measured current to the distribution. A joint inversion of the characteristics of several probes is a subject of current research.

## ACKNOWLEDGMENTS

The authors acknowledge the NSF EPSCoR FTPP project (OIA-2148653), the FTPP Year-5 seed funding project for coupling PAMAR with ODIL, and the Voyager cluster at CSPAR. Thanks to V. A. Godyak and V. I. Demidov for useful discussions.

## AI USE DISCLOSURE

The authors used Claude (Anthropic) to assist with code development, data analysis, and manuscript preparation, and Grammarly to improve English. The authors developed the original PAMAR code and the ODIL link, specified each task, checked the scripts and results, and take full responsibility for the content.